\documentclass[letterpaper]{article}
\usepackage[draft]{aaai2026}
\usepackage{times}
\usepackage{helvet}
\usepackage{courier}
\usepackage[hyphens]{url}
\usepackage{graphicx}
\usepackage{natbib}
\usepackage{caption}
\usepackage{booktabs}
\ifdefined\pdfinfoomitdate\pdfinfoomitdate=1\fi
\title{Wi-Fi Sentry: Detecting a Person Crossing a Wi-Fi Link\\
from Beamforming Feedback}
\author{Ethan Anderson}
\affiliations{Florida State University, Tallahassee, Florida, USA}

\begin{document}
\maketitle
\begin{abstract}
Can a stationary router and phone detect a person walking between them? We study this question using the compressed beamforming feedback that a phone sends during a sustained download. In each three-second trial, we measure how much one encoded angle changes between consecutive reports across 250 subcarrier groups. A logistic regression trained on five sessions distinguished walking across the link from standing still in all 50 trials of a held-out session that day and all 50 trials of another session four days later. A single threshold on the 90th percentile of angular change matched this result. A classifier given only the report count scored 59 of 100 on the same trials. Replaying both complete test recordings produced one alarm during each crossing cue, along with four alarms during unlabeled intervals. The measurements show that brief changes in feedback separate the two instructed actions on this link. The additional alarms illustrate why accuracy on cued trials alone cannot establish a continuous false-alarm rate.
\end{abstract}

\section{Introduction}

A person walking between a router and a stationary phone changes the paths by which radio energy reaches the receiver. The phone estimates the resulting channel to receive data. These measurements, known as channel state information (CSI), can reveal movements much smaller than a step. 2FiA extracts respiration and the weaker heartbeat signal from CSI and uses the two physiological rhythms to verify identity \citep{twofia2026}.

An access point (AP) using explicit beamforming requests a summary of the channel to steer downlink transmissions. The client returns this summary as a compressed beamforming feedback matrix (BFM). BFMSense measured respiration and tracked walking trajectories from successive feedback reports \citep{bfmsense2024}. BFMScan showed that the feedback from a single AP--client pair also preserves the directions of dominant propagation paths \citep{bfmscan2026}. A crossing poses a narrower question. A person traversing the link may disturb many frequencies for only part of a trial. How much of the feedback does a detector need to recognize that disturbance?

We test this idea with Wi-Fi Sentry, a binary classifier trained on feedback captured while one person followed cues to walk across the link or stand still. For each three-second trial, it summarizes changes in one feedback angle and combines three statistics with logistic regression. A threshold on the upper tail of angular change matched this classifier on two sessions excluded from training. We also replayed those recordings continuously to see where alarm times fell relative to the cues.

\section{Background and Related Work}

2FiA uses the way heartbeat intervals vary with inhalation and exhalation to check the cardiac signal recovered from CSI. It extracts features of both rhythms to authenticate a person \citep{twofia2026}. A single walk through the gap has no prescribed period. A useful statistic for this task must retain a disturbance even when it occupies only part of the observation window.

In explicit downlink beamforming, the AP sends a sounding transmission. For each reported frequency group, the client represents the dominant right singular vectors of its channel estimate with quantized phase and rotation angles, denoted by $\phi$ and $\psi$. A monitor-mode receiver can capture the feedback traveling from client to AP. BFMSense derived the relationship between the feedback and CSI and showed how a ratio of two feedback matrix elements cancels a common time-varying factor. The phase of this ratio varies with the length of a moving reflection path, which provides a way to estimate displacement \citep{bfmsense2024}.

The encoded angles and the physical direction of a radio path have distinct meanings. BFMScan reconstructed a spatial subspace from the reported matrices and used multiple signal classification (MUSIC) to estimate an angle-of-departure spectrum. The authors tracked a communicating device, including when stationary, and separated breathing motions of several people by their angular and temporal signatures \citep{bfmscan2026}. In preliminary captures on our link, $\phi_{11}$ tended to remain stable during stillness and changed across many subcarriers during walking. A BFMScan-style MUSIC plot also varied during walking, although its angular scale relied on an uncalibrated antenna-array model. This observation led us to use changes in the encoded $\phi_{11}$ directly as the input to a crossing classifier.

\section{Data Collection}
\paragraph{Link and traffic.}
We placed an ASUS RT-AX2U AP and an Apple iPhone 17 Pro Max on opposite sides of a wide gap between two tables. Both endpoints stayed in place. A single participant walked back and forth across the AP--client path on crossing trials and stood still on still trials. The phone continuously downloaded an iperf3 stream from a Lenovo ThinkPad running Linux. An Ethernet cable connected the ThinkPad to port LAN~1 on the router, so the download traversed the wireless downlink from the AP to the phone. An Apple M3 MacBook Air listened in monitor mode on primary channel~36 with an 80\,MHz channel width. A capture filter selected compressed beamforming action frames sent by the phone to this AP.

An earlier capture on this link illustrates why we kept the download running. The usable feedback rate was 9.32 reports/s before a traffic pause, fell to 0.26 reports/s during the pause, and returned to 9.36 reports/s afterward. This exploratory capture preceded the labeled trials and contributed no training examples.

\paragraph{Trials and labels.}
Each session contained an equal number of crossing and still trials in shuffled order. The capture computer announced the next action and sounded two tones three seconds apart. It logged each boundary just before dispatching the corresponding tone, using the capture clock. We assigned all reports from the start time up to, but excluding, the end time to one example. The labels record the instructed action across that interval. The exact time the participant crossed the link and any movement between cues were unannotated.

We recorded six sessions on the first day and a seventh four days later. The first session contained 10 trials and each subsequent session contained 50, for a total of 155 crossing and 155 still trials. The labeled intervals contained 8,943 complete reports. A three-second trial contained a median of 29 reports (range 24--32). The decoded clips for the later-day test contain only cue-relative timestamps and angles.

\section{Method}
\begin{figure}[t]
\centering
\includegraphics[width=\columnwidth]{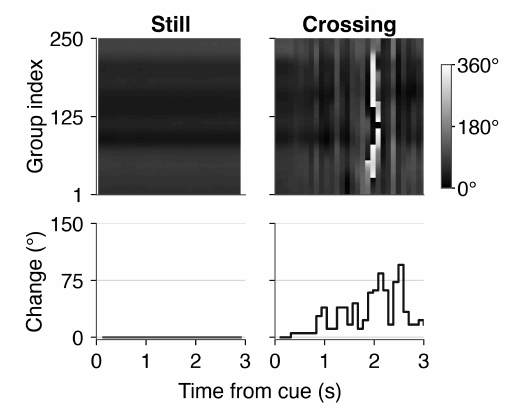}
\caption{The first still trial and first crossing trial in the later-day session. Top panels show $\phi_{11}$ in degrees on the same grayscale, from black at zero to white at 360 degrees, with one row per reported group. Bottom panels show the median absolute angular change across groups between consecutive reports. Elapsed time uses the recorded timestamps.}
\label{fig:signals}
\end{figure}

\paragraph{Decoding.}
The client sent 802.11ax single-user $4\times2$ reports with grouping $N_g=4$. Each report carried feedback for 250 subcarrier groups. For each group, the decoder reads the first encoded phase angle, $\phi_{11}$, directly from the compressed bitstream. Its six-bit code $q$ gives the bin midpoint $(q+0.5)\,360^\circ/64$. Thus a trial with $T$ reports yields a $T\times250$ array of angles. Figure~\ref{fig:signals} shows two examples alongside the angular changes used for classification.

\paragraph{Motion features.}
Let $\phi_{t,k}$ denote the decoded angle for report $t$ and group $k$. Between consecutive reports the shortest angular distance at each group, in degrees, is
\begin{equation}
 \delta_{t,k}=\left|\big((\phi_{t,k}-\phi_{t-1,k}+180)\bmod 360\big)-180\right|.
\end{equation}
For example, a change from $359^\circ$ to $1^\circ$ has distance $2^\circ$. We take the median $d_t$ of $\delta_{t,k}$ over all 250 groups, limiting the influence of changes confined to a few subcarriers. From the $T-1$ successive values of $d_t$ we extract the median, the 90th percentile and the maximum. The median describes change sustained through a trial. The upper-tail features can capture a brief disturbance as the participant crosses. Each trial must contain at least 10 finite reports spanning at least 2\,s, with strictly increasing timestamps and no inter-report gap greater than 0.75\,s.

Figure~\ref{fig:signals} illustrates what the two stages of aggregation retain. In the still trial, we observed 641 angle-bin changes in 7,000 comparisons between successive reports at the same frequency group. Only 14 to 41 of the 250 groups changed at any given transition, so the across-group median was zero at all 28 transitions. In the crossing trial, that median was positive at 27 of 29 transitions. Its median over time was $16.875^\circ$, but it peaked at $95.625^\circ$ about 2.49\,s after the cue. Thus the flat trace in the still panel can coexist with bin changes at individual frequencies, while the peak in the crossing panel records a change shared across much of the band.

\paragraph{Classifier.}
Within each training split we standardize each of the three features using its training mean and standard deviation. We fit a binary logistic regression with an $L_2$ penalty, inverse regularization strength $C=1$, the L-BFGS optimizer and a limit of 1,000 iterations. We classify scores of at least 0.5 as crossing. For standardized features $z_j$, the crossing score is the logistic function of $b+\sum_j w_jz_j$. The final fit has intercept $b=0.525$ and weights given in Table~\ref{tab:model}, rounded to three decimals.

\begin{table}[t]
\centering
\begin{tabular}{lrrr}
\toprule
Feature of $d_t$ & Mean ($^\circ$) & SD ($^\circ$) & Weight $w_j$ \\
\midrule
Median          &  8.953 &  7.523 & 1.471 \\
90th percentile & 24.747 & 20.325 & 2.215 \\
Maximum         & 39.670 & 34.011 & 2.049 \\
\bottomrule
\end{tabular}
\caption{Feature scaling and standardized logistic regression weights fitted on the 210 development trials.}
\label{tab:model}
\end{table}

\paragraph{Live inference.}
The monitor applies the same feature extractor and saved classifier to the trailing three seconds of feedback every 0.5\,s. In addition to the trial quality checks, reports must reach within 0.5\,s of each end of the window. Insufficient coverage yields a waiting or gathering state. A positive decision sounds an alarm once, and the next valid still decision rearms it.

\section{Evaluation}

\paragraph{Session-level splits.}
We used five sessions from the first day for development. Each validation fold held out one entire session and fit the scaler and classifier on the remaining four. The crossing decision used the fixed threshold of 0.5 in every fold. We then fit both components on all 210 development trials. A sixth session tested transfer to another recording on the same day. A seventh tested the saved model four days later. Each test contained 25 still and 25 crossing trials. All 310 labeled intervals passed the coverage checks. Reprocessing the original recordings reproduced the saved model parameters and all 260 original development and same-day test scores. The decoded clips for the later test yielded the same features as their source recording.

\begin{table}[t]
\centering
\begin{tabular}{llrr}
\toprule
& & \multicolumn{2}{c}{Predicted class} \\
\cmidrule(lr){3-4}
Session split & Actual class & Still & Crossing \\
\midrule
Development & Still & 105 & 0 \\
(out of fold) & Crossing & 0 & 105 \\
\addlinespace
Same-day test & Still & 25 & 0 \\
 & Crossing & 0 & 25 \\
\addlinespace
Later-day test & Still & 25 & 0 \\
 & Crossing & 0 & 25 \\
\bottomrule
\end{tabular}
\caption{Confusion matrices in trial counts. Each development trial was predicted once, by the fold that omitted its session. The two test matrices use the same frozen model.}
\label{tab:cm}
\end{table}

\paragraph{Trial classification.}
Table~\ref{tab:cm} gives 100\% accuracy and 100\% recall for each class in all three splits. The same-day test contained the most ambiguous test crossing. Its median, 90th percentile and maximum angular changes were $11.25^\circ$, $22.50^\circ$ and $28.125^\circ$, respectively, yielding a score of 0.508 against the 0.5 threshold. The highest still score in that session was 0.067. Four days later, the highest still score was 0.035 and the lowest crossing score was 0.985. The margin therefore differed substantially between the two sessions despite identical accuracy.

\paragraph{Which features identify a crossing?}
We repeated the session-level evaluation with each angular feature as the sole input to logistic regression. As a control, we also fitted a model whose only input was the number of complete reports in the trial. Each fit used the same training sessions, standardization procedure, regularization and decision threshold as the full model. Table~\ref{tab:single-input} reports the number of correct decisions.

\begin{table}[t]
\centering
\begin{tabular}{lrrr}
\toprule
& \multicolumn{1}{c}{Dev.} & \multicolumn{2}{c}{Test session} \\
\cmidrule(lr){3-4}
Input & (of 210) & Same day & Later day \\
\midrule
Report count       &  94 & 29 & 30 \\
Median change      & 205 & 49 & 50 \\
90th percentile    & 210 & 49 & 50 \\
Maximum change     & 209 & 47 & 50 \\
All three changes  & 210 & 50 & 50 \\
\bottomrule
\end{tabular}
\caption{Correct trial classifications for logistic regression with each input. Development counts pool the five held-out folds. Each test session contains 50 trials, balanced by class.}
\label{tab:single-input}
\end{table}

The single-feature models missed different crossings on the same day. The median-only model missed a trial whose median change was just $5.625^\circ$, even though its 90th percentile reached $47.25^\circ$. The 90th-percentile-only and maximum-only models both missed the crossing that scored 0.508 under the full model. All of the single angular features classified every later-day trial correctly.

\begin{figure}[t]
\centering
\includegraphics[width=\columnwidth]{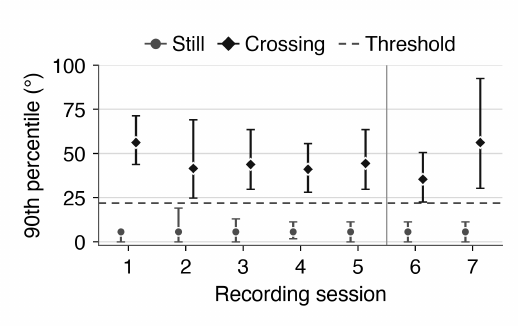}
\caption{Trial-level 90th percentile of $d_t$ by session and instructed action. Markers show class medians and bars span the observed minimum and maximum. The dashed threshold was fitted on sessions 1--5. Sessions 6 and 7 are the same-day and later-day tests, respectively.}
\label{fig:features}
\end{figure}

\paragraph{Sensitivity to the decision threshold.}
The logistic fit on the 90th percentile placed its decision boundary at $22.53^\circ$, just above the $22.50^\circ$ crossing it missed. We also examined a simple rule that places the threshold halfway between the largest still value and smallest crossing value in each training split. This rule classified all 210 out-of-fold trials correctly. On the full development set, the two extremes were $19.125^\circ$ and $24.750^\circ$, giving a threshold of $21.94^\circ$. Applied unchanged, it classified all 50 trials correctly in each test. The smallest same-day crossing in Figure~\ref{fig:features} fell between these two thresholds. That trial accounts for the difference in accuracy between the two rules.

\paragraph{Comparing trials with equal report counts.}
Both classes had a median of 29 reports in each test session. We therefore compared the 68 test trials with exactly 29 reports, holding the number of consecutive-report comparisons fixed at 28. The largest 90th-percentile change among the 39 still trials was $11.25^\circ$. The smallest among the 29 crossings was $22.50^\circ$. This separation at a common report count supports an explanation based on angular change. The comparison leaves one timing effect open. Our features measure change per pair of reports, and the same report count can include different gaps between measurements.

\paragraph{From decisions to alarms.}
We replayed each complete test recording in timestamp order, anchoring the 0.5~s evaluation grid at its first decoded report. We counted new alarms whose onset fell within a cue interval. Each of the 25 crossing cues in each recording contained one new alarm, and none began in any of the 50 still cues. Median time from crossing cue onset to the alarm was 2.28~s in the same-day session and 1.84~s four days later. These intervals include the participant's response to the cue.

In one same-day still trial, a sliding window scored 0.989 just 0.13~s after the cue began. Most of that window preceded the cue. The alarm was already latched. In each test recording, one alarm began before the first cue and one began between trials. All four fell outside labeled intervals.

\section{Discussion}

\paragraph{Feedback availability.}
The held-out trials had good report coverage during a sustained download. To probe the coverage requirement, we retained every second, third, or fourth report in each later-day test clip, starting with the first. With every second or every third report, all 50 clips remained scorable and correct. With every fourth report, each clip fell below the minimum of ten and the detector abstained on all 50. This controlled thinning measures sensitivity to regular reductions in sampling. Bursty losses or a client that receives little traffic could produce different gaps.

\paragraph{Scope of the result.}
The still class includes a stationary person, and every positive trial follows a cued walk through the gap. The labels therefore support recognition of this movement under the recorded conditions. A bystander moving elsewhere, a changed device position, or a moving object could also perturb the link. The two dates and repeated sessions cover one participant and one device pair. Testing independent people, placements, and traffic patterns would establish which aspects of the learned threshold transfer. Continuous annotation of all movement would also permit event-level precision and delay measured from physical crossing onset.

\section{Conclusion}
On a stationary router--phone link carrying a steady download, the upper tail of changes in a single feedback angle separated crossing from stillness in two held-out sessions. The smallest same-day crossing value, $22.50^\circ$, lay $0.56^\circ$ above the midpoint threshold and $0.03^\circ$ below the single-feature logistic threshold. Four alarms began outside the labeled trials. Estimating a false-alarm rate in everyday use requires movement labels throughout the recording.

\bibliography{references}
\end{document}